\documentclass[a4paper,12pt]{article}
\usepackage{amssymb,amsmath}
\usepackage{float}
\usepackage{graphicx}

\begin{document}
\title{Laser light supersolids}

\author{T.\ Ackemann\\
SUPA and Department of Physics, University of Strathclyde, \\ Glasgow G4 0NG, Scotland, UK}
\date{ \today}
  \maketitle
\abstract{
Supersolids combine crystalline spatial order with long-range phase coherence and superfluid-like behaviour. Inspired by the fruitful analogy between nonlinear wave equations for light and atomic condensates investigated in the field of fluids of light, the possibility to interpret self-organized transverse structures in semiconductor lasers as light or photonic supersolid states is investigated. A theoretical framework based on Maxwell-Bloch and complex Swift-Hohenberg equations predicts the spontaneous breaking of phase and translational symmetries through finite-wavenumber instabilities and provides a mean-field (T=0) description of light supersolids. Experimental investigations are performed in broad-area vertical-cavity surface-emitting semiconductor lasers (VCSELs). Experimental studies of square and circular VCSELs reveal stripe and ring-shaped emission patterns exhibiting long-range spatial coherence and narrow Fourier spectra. Boundary-pinned stripe states are observed in square devices, whereas quasi-one-dimensional periodic structures with periodic boundary conditions are supported in circular geometries. Analysis of the spontaneous-emission background indicates partial photon thermalization and chemical potentials approaching zero at the onset of structure formation. These observations establish a direct connection between transverse laser pattern formation, photon condensation, and supersolid physics. The observed states are interpreted as a weak-coupling photonic analogue of recently demonstrated polariton supersolids. 
}
\section{Introduction} \label{sec:intro}
Recent years have seen an interesting and fruitful cross-fertilization of ideas between photonic and atomic nonlinear many-body systems based not the least on the mathematical equivalence between the nonlinear Schr{\"o}dinger equation (NLSE) and the Gross-Pitaevskii equation (GPE), being the archetypical lowest order equations to capture nonlinear effects in nonlinear beam propagation and nonlinear atom optics, respectively \cite{carusotto13,glorieux25}. On the one hand, phenomena like solitons and modulational instability known in nonlinear optics \cite{berge98,stegeman99,ackemann09a} were also found in atomic Bose-Einstein condensates (BEC) \cite{nguyen17,dicarli19}. On the other hand, concepts like superfluidity, Bogoliubov dispersion relations, speed of sound and thermalization were transferred from atomic system to nonlinear optics leading to the field referred to as quantum fluids of light \cite{carusotto13,glorieux25}  and realized via nonlinear beam propagation in alkaline vapors  \cite{fontaine18,santic18} or media with thermal nonlinearities \cite{vocke16}. In between, polaritons in strongly coupled microcavities constitute another -- however open -- quantum fluid of light system which is mixed light-matter \cite{carusotto13}. Polaritons also show phenomena like condensation, superfluidity, modulational instability and solitons\cite{carusotto13,sich12,ma26}.

In this spirit, this article asks the question whether self-organized transverse laser structures can be interpreted as light supersolids. Supersolids are an intriguing state of matter which combine superfluidity of an interacting  BEC with the spatial structure of a crystal \cite{leggett70,langen22}. They were originally predicted for He in the context of condensed matter physics \cite{andreev69,leggett70} but their observation in condensed matter systems remains elusive. Indications in low temperature solid helium \cite{kim04} were later reinterpreted by the same group \cite{kim12}. However, supersolids are thought to exist in the crust of neutron stars based on modelling \cite{chamel08}. An alternative pathway for the observation in the laboratory was opened by the prediction of Ref.~\cite{santos03} that ultracold, i.e.\ quantum degenerate, gases of atoms with permanent magnetic dipoles can provide the spatially oscillating interaction required to form a spatially periodic phase. Observation by several groups followed soon using different atomic species and in quasi-1D as well as 2D geometries \cite{tanzi19,boettcher19,chomaz19,norcia21a,biagioni22,biagioni24,boettcher21,chomaz23}. Spatially oscillatory interactions between atoms can be also mediated by light, and supersolids in spin-orbit coupled superlattices \cite{li17,chisholm26} and transversely pumped cavities were reported \cite{mottl12,leonard17}. Supersolid phases have been also identified in strongly coupled polariton microcavities \cite{trypogeorgos25,muszynski26,morin26}.

From a symmetry point of view, a supersolid breaks simultaneously the phase symmetry of the wavefunction and the translational symmetry spontaneously. This also implies that the order should appear through a phase transition. Similarly to a BEC, a laser breaks the phase symmetry as a coherent field develops. A transverse laser mode or structure breaks also the translational symmetry (within the limitations of a practical setup). Laser also show strong interactions, in the simplest case Kerr-like, i.e.\ cubic in field amplitude, as in the NLSE and GPE, mediated by the gain medium.  Hence it appears to be reasonable to investigate communalities between lasing emission and supersolids. The periodic spatial light structures emerging from the strongly coupled polariton microcavities \cite{trypogeorgos25} has been named light or photonic supersolid in news and press releases, e.g.\ \cite{gianfate25,ocallaghan25,riccio25}. Transverse structures in lasers are the weakly coupled counterpart to these and one might argue that they are more ``light supersolids'' than the emission from the polaritons as there is no quantum coherence, respectively quasi-particle formation, between the light and matter degrees of freedom in a laser.  However, I stress that no non-trivial light structure exists as ``light only'' as any optical nonlinearity is mediated by matter also in nonlinear optics in general, and for the propagating fluids of light by the alkaline vapors in particular. (It might be an interesting point to consider whether there might be a light supersolid in vacuum once we can reach light intensities where the vacuum becomes nonlinear but currently we are far from this situation.) A recent theoretical suggestion for a light supersolid in weakly coupled semiconductor microcavities has been put forward independently in \cite{figueiredo26}.

Another interesting connection between photonic and atomic systems is provided by the fact that spontaneous emission is linked to a thermodynamic approach to many-body photonic systems, in particular the question of thermalization and condensation of photons. Coherent on-axis emission of photons from dye-filled microcavities was identified as photon BEC \cite{klaers10}. More recently, corresponding phenomena were found in semiconductor microcavities \cite{barland21,pieczarka24,schofield24}. Photons are absorbed and remitted by the gain medium multiple times before they escape from the cavity. As a result, for complete thermalization,  the photon population of transverse modes follows a Bose-Einstein distribution (or far below threshold) a Boltzmann distribution with a temperature which is roughly the temperature of the host medium. This thermal distribution corresponds to the uncondensed atom fraction in an atomic experiment, being it a BEC or a supersolid. Also in the latter, a supersolid will exist on top of a thermal atomic distribution.

The aim of the article is to motivate the correspondence between laser structures and supersolids in more detail, although it will remain mostly qualitative. In Sec.~\ref{sec:theo} a brief theoretical framework will be provided. In Sec.~\ref{sec:VCSEL},  vertical-cavity surface-emitting lasers (VCSELs) are introduced. This form of semiconductor microcavities provide a good platform to investigate transverse spatial laser structures as they have a high Fresnel number, i.e.\ ratio of transverse to longitudinal length scales. A simple setup allows access to real space structures and their Fourier spectra (Sec.~\ref{sec:setup}, \ref{sec:data}). I will discuss then two cases. First, square lasers allow stripe-like structures, which are however pinned by the boundaries in a real system (Sec.~\ref{sec:square}). Second, circular lasers with enhanced carrier density at the perimeter allow for the realization of quasi-1D structures with periodic boundary conditions (Sec.~\ref{sec:circ}). After a discussion of the observations in Sec.~\ref{sec:dis}, the article will close with a brief summary and outlook in Sec.~\ref{sec:sum}.

\section{Theory} \label{sec:theo}
Typical stable laser cavities using curved mirrors do not have translational symmetry. Hence only cavities with planar-planar mirrors are suitable for the intended study and indeed have been studied in the past for self-organization in nonlinear optical and polariton systems \cite{lugiato87,tlidi93,jakobsen92,firth94,lega94a,carusotto13}. Their eigenmodes are plane waves. The selection of the tilt angle with respect to the optical axis and hence the lattice period stem from the  resonance condition in  plano-planar cavities: a plane wave is resonant, if it experiences a phase shift of $2\pi$ over the round-trip.  Assuming a Fabry-Perot resonator of length $L$, this imposes the condition  $k_z\, 2L= m 2\pi$ ($m$ integer) onto the longitudinal component of the wavenumber $k_z$. If the optical frequency $\omega$ (and thus the wave
number $k$) is larger than the resonant frequency $\omega_c$ (wave vector $k_c$) for on-axis radiation, the resonance condition can be reestablished for a wave which  is tilted by an angle $\Theta$ such that $k_c=k_z$ (cf.\ Fig.~\ref{fig:basic-vcselscheme}c). The transverse wave vector $q = k \sin{\Theta}$ of the resonant tilted wave is obtained in leading order (paraxial limit) as
 \begin{equation}\label{phaselag}
(k-k_c)  = \frac{q^2}{2k} \approx \frac{q^2}{2k_c}\quad \mbox{or} \quad \omega-\omega_c \approx \frac{q^2 c}{2k_c} ,
 \end{equation}
i.e.\ the cavity has a parabolic dispersion relation relating detuning to resonance to the square of the transverse wavenumber.

The detailed theoretical description is based on the Maxwell-Bloch equations for a two-level laser (e.g.\ \cite{coullet89,lega94}) describing the coupled nonlinear dynamics of the optical field $E$, the dielectric polarization $P$ and inversion $N$:
\begin{subequations}\label{eq:MBE}
\begin{align}
  \frac{\partial}{\partial t}\, E =  &=   -\kappa\, E\, - i a \nabla^2 E  + \kappa\, P \label{eq:E}\\
  \frac{\partial}{\partial t}\, P  &= (r - N)\, E  - (1 + i\Omega)\, P\label{eq:P}\\
  \frac{\partial}{\partial t}\, N &=  -  \gamma\, N + \frac{1}{2}\left(E^{*}P + E\,P^{*}\right) \label{eq:N}.
\end{align}
\end{subequations}
Here time is scaled to the decay rate of the dielectric polarization. $r$ represents the pump rate, $\gamma$ the decay rate of the inversion, $\kappa$ the decay rate of the cavity and $\Omega$ the normalized difference between the atomic frequency and the cavity resonance. $a$ is the diffraction parameter and contains length and Finesse of the cavity.
It is well known \cite{lega94,lega95} that for plane waves of the form $E\sim  \exp{[i(qx+\omega t)]}$, threshold is minimal for $\Omega =a q^2$ (for $\Omega >0$), i.e.\ the laser will emit a structured state, and $\omega = -\Omega$. As the reference frequency for the system (\ref{eq:MBE}) is the cavity resonance $\omega_c$, this implies that the laser runs on the frequency of the gain peak. For $\Omega <0$, $q=0$ has the lowest threshold and hence emission is homogeneous. This matches the arguments given above.

Usually, including in semiconductors, the decay rate of the dielectric polarization  is the fastest time scale ($\gamma$ ,  $\kappa \ll 1$). Assuming for the moment that also $\kappa \ll \gamma$ (good cavity limit or class-A laser), it is instructive to adiabatically eliminate both the dielectric polarization and the inversion by solving (\ref{eq:P}) and (\ref{eq:N}) for the stationary state and inserting into (\ref{eq:E}). One arrives at a Ginzburg-Landau type equation \cite{coullet89}:
\begin{equation} \label{eq:E_NLSE}
\frac{\partial}{\partial T}\, E \, = \,    (1-i\Omega)\, E\, -|E|^2 E+ i\Omega |E|^2 E + i a \nabla^2 E  .
\end{equation}
Here time is rescaled in a suitable way including the distance to threshold. This is a dissipative generalization of the Nonlinear Schr\"odinger equation (NLSE) from nonlinear optics, respectively the Gross-Pitatevski equation (GPE) from nonlinear atom optics. For $\Omega <0$, the homogeneous state is the one selected at threshold and the interactions self-defocusing (repulsive in GPE terminology). For a passive cavity (i.e.\ no inversion), this is the situation where Chiao and Boyce \cite{chiao99} calculated the excitation spectrum and showed that it matches the Bogoliubov dispersion relation for superfluids. This idea has opened up the fruitful field of quantum fluids of light \cite{carusotto13,glorieux25} and superfluidity and the breakdown for superfluidity at high velocities has been measured in a propagation experiment in defocusing Rb vapor \cite{fontaine18}.

However, (\ref{eq:E_NLSE}) is not directly helpful to look at supersolids, i.e.\ structured light fluids, as for $\Omega >0$ all transverse wavenumbers and not only a small range become unstable. This is an artefact of the adiabatic elimination of the polarization as under the assumption of a fast decay of the dielectric polarization the gain peak has infinite spectral width. This can be remedied by a more careful elimination procedure \cite{oppo09}, the introduction of a spectral filter \cite{babushkin03} or the extension to higher-order spatial derivatives \cite{staliunas93,lega94,lega95}. The latter leads to a complex Swift-Hohenberg equation, which after extension to the semiconductor case  reads \cite{hochheiser97}:
\begin{subequations} \label{eq:SCSHE}
\begin{align}
  (\kappa + 1)\frac{\partial E}{\partial t}
  & = & \kappa (r - 1)\,E
  - \frac{\kappa}{(1+\kappa)^2}\left(\Omega + a\nabla^2\right)^2 \, E
  + i a \nabla^2 E
  - i  \kappa \Omega E
  - \kappa(1-i\alpha)\, N\, E \label{eq:cSHE}\\
  \frac{\partial N}{\partial t} & = & -\gamma N + |E|^2 \label{eq:SHE_N}.
  \end{align}
\end{subequations}
Here $r$ represents the pumping parameter ($r=1$ corresponds to threshold) and $N$ is a suitable scaled relative carrier density replacing the inversion in the 2-level equations. $\alpha$ denotes Henry's alpha-factor and is responsible for phase-amplitude coupling in semiconductor lasers \cite{henry82}. It stems from the asymmetry of the gain spectrum of semiconductor lasers which implies that a change of carrier density changes refractive index even if the laser operates at the gain maximum \cite{henry82,hochheiser97}. It usually positive in the notation used in most literature and here (but \cite{hochheiser97} uses the opposite convention). The complex Swift-Hohenberg equation is coupled to a mean flow as in semiconductor lasers (class-B lasers) the inversion is not faster than the field, but typically a factor of 10 to 100 slower ($\gamma \approx (0.01-0.1)\kappa$). A real Swift-Hohenberg equation has been first derived as an order parameter equation for convection cells \cite{swift77} but is widely regraded as an archetypical equation to describe self-organization to a periodic state at finite wavenumber in rotationally invariant systems \cite{malomed87,bestehorn99,dawes16}. The forth order derivative in (\ref{eq:cSHE})
is the natural next higher order extension to the second-order  diffraction  term (Eq.~(\ref{eq:E_NLSE}) and the extension to a complex diffusion term in\cite{coullet89}) in an isotropic system. The term $\left(\Omega + a\nabla^2\right)^2$ is responsible for the length scale selection and will favour wavenumbers around $q_c= \sqrt{-\Omega/a}$ in the excitation spectrum until $q_c$ undamps at threshold. This corresponds to the emergence of the so-called roton minimum at finite $q_c$ in the excitation spectrum of an atomic system leading to the proposed transition to the supersolid in condensed matter \cite{landau47} (not observed) and then predicted and observed for Bose-Einstein condensates of magnetic atoms \cite{santos03,ripley23,chomaz18}.

The complex extension of the SHE allows obviously for the breaking of the U(1)-phase symmetry of the complex field in addition to the spatial symmetry as required for a supersolid wavefunction. A detailed treatment is beyond the scope of this paper but one can make the following observations: For $q\approx q_c$ the wave-number selecting term in (\ref{eq:cSHE}) will be zero or small. Substituting for the sake of an easy argument the stationary solution of (\ref{eq:SHE_N}) into the complex SHE (\ref{eq:cSHE}) yields then a cubic term in the field providing saturation of growth via its real part and nonlinear interactions via it is imaginary part proportional to $\alpha$. Hence (\ref{eq:SCSHE}) constitutes a dissipative extension of a GPE-like light fluid with attractive ($\alpha >0$) or repulsive  ($\alpha <0$, see below Sec.~\ref{sec:sum})  interactions undergoing a spontaneous transition to a coherent structured state breaking simultaneously phase symmetry, translational symmetry and in 2D rotational symmetry. This motivates the discussion of these states as light supersolids. They are the weak coupling counterpart of recent work of supersolid states in polariton condensates, i.e.\ strongly coupled microcavities  \cite{trypogeorgos25,muszynski26}, which are also out-of-equilibrium condensates due to cavity losses and driving.

\section{Experimental methodology}\label{sec:methods}
\subsection{Devices}\label{sec:VCSEL}
\begin{figure}[hbt]
\centering \includegraphics[width=.7\textwidth]{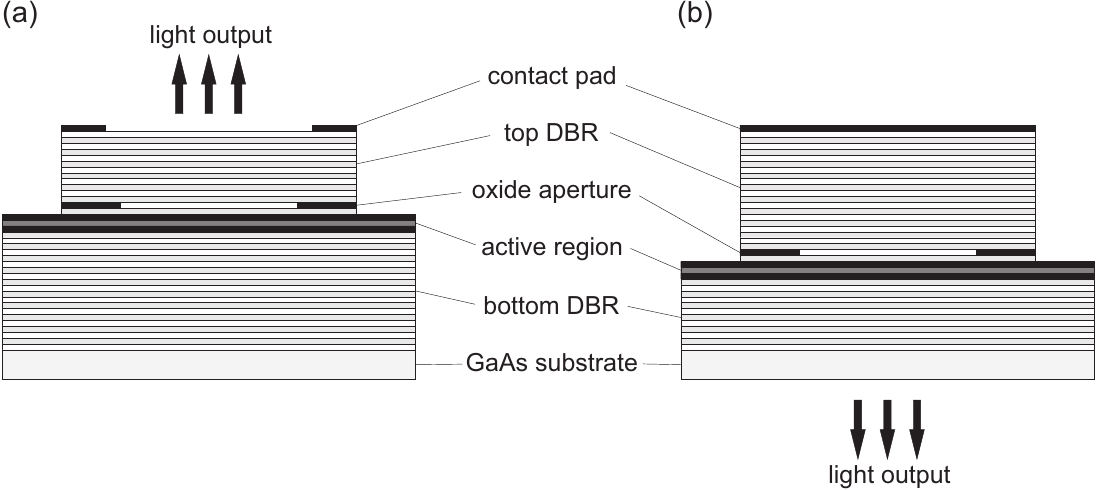}\raisebox{1.5cm}{\includegraphics[width=4.5cm]{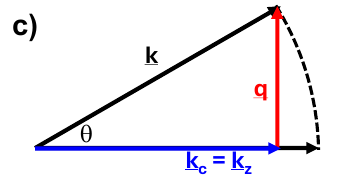}}
\caption{Schematic cross-section of the square top-emitting VCSELs (a)
and the circular bottom-emitting VCSELs (b). c) illustrates the cavity resonance condition as discussed in text.
\label{fig:basic-vcselscheme}}
\end{figure}

For an experimental investigation, I turn to semiconductor microcavities. VCSELs are plano-planar semiconductor microcavities in which a thin gain medium, typically quantum wells, is enclosed in a high Finesse cavity defined by high-reflectivity distributed Bragg reflectors (DBR, Fig.~\ref{fig:basic-vcselscheme}). The cavity length is very short, typically about 1.2~$\mu$m, so that only a single longitudinal mode overlaps with the gain spectrum. However, they can have a large transverse aperture (here 30~$\mu$m and 80~$\mu$m) so that very high transverse modes can be supported which makes them attractive for studies of transverse laser modes. The first observation of stripe-like mode well described by two peaks in Fourier space (compared to Laguerre- or Hermite-Gaussian modes typical for smaller VCSELs) was in \cite{hegarty99}. The large number of modes make broad-area VCSELs also interesting for studying thermodynamic properties and the question of photon thermalization and photon condensation. This aligns with the arguments made for light supersolids in weakly coupled semiconductor microcavities in \cite{figueiredo26} although I caution that their scheme involves a cavity with curved mirrors and hence doesn't allow for spontaneous symmetry breaking, in principle. However, the model might be adapted for plano-planar cavities.

The first type of devices investigated are emitting around 780~nm. Their properties were described in detail in \cite{schulz-ruhtenberg05,babushkin08,schulz-ruhtenberg08t} and similar devices were used in \cite{huang02,chen02}. These constitute so-called top emitters, i.e.\ current injection is via a metallic contact with a square opening on the side of the p-contact (Fig.~\ref{fig:basic-vcselscheme}a), whereas the n-contact is homogeneously metallized on the substrate. The active region consists of three Al$_{0.11}$Ga$_{0.89}$As quantum wells with Al$_{0.36}$Ga$_{0.64}$As barriers in between. The emission wavelength is around 780~nm. The active region is encased by Al$_{0.36}$Ga$_{0.64}$As spacer layer with a thickness of $\lambda$. The cavity is closed by two highly reflective distributed Bragg mirrors (DBR), consisting of 48 (bottom) and 31 (top) layers, respectively.
A laterally oxidized Al layer above the active region provides current and optical confinement. The investigated device has an aperture size of 30$\times$30 $\mu\rm{m}^2$.  The large index contrast between aluminium oxide ($n\approx 1.7$) and GaAs ($n\approx 3.6$) provides effective waveguiding for off-axis modes and can be considered to be distributed evenly across the cavity with an effective contrast of -0.026 \cite{hadley95,schulz-ruhtenberg08t}. Crucially for these investigations, this guiding converts the off-axis modes into guided modes in spite of the fact that a planar-planar cavity is only marginally stable.

The circular devices under study are oxide-confined bottom-emitting VCSELs (Fig.~\ref{fig:basic-vcselscheme}b) emitting at around 980~nm similar to the ones described in \cite{grabherr99,schulz-ruhtenberg08t,schulz-ruhtenberg09a}.  In the bottom emitting geometry, emission takes place through a window of the metallization in the thinned, nearly transparent substrate, whereas the injection at the p-mirror is via a disk contact. As the distance of the active QW layers to the top of the p-contact is much smaller than the distance to the bottom of the substrate (not to scale in  Fig.~\ref{fig:basic-vcselscheme}), the current injection and hence carrier distribution is much more homogeneous in bottom emitters than in top emitters \cite{grabherr99}. However, crucially for the investigations reported below a small enhancement of carriers at the perimeter survives. The core of the device is conceptually identical  to the 780~nm VCSEL taking into account the need for different material compositions for emission at 980 nm.The active zone consists of three InGaAs/GaAs quantum wells of thickness 8~nm embedded in a spacer layer with a thickness of one wavelength. The DBR mirror on the p-side consists of
33 layers plus a metallic mirror. The n-mirror has only 21.5 layers and is used for outcoupling.  The size of the active area is defined by a 30 nm-thick oxide aperture with a diameter of 80~$\mu$m.

\subsection{Experimental setup}\label{sec:setup}
\begin{figure}[hbt]
\centering\includegraphics[width=\textwidth]{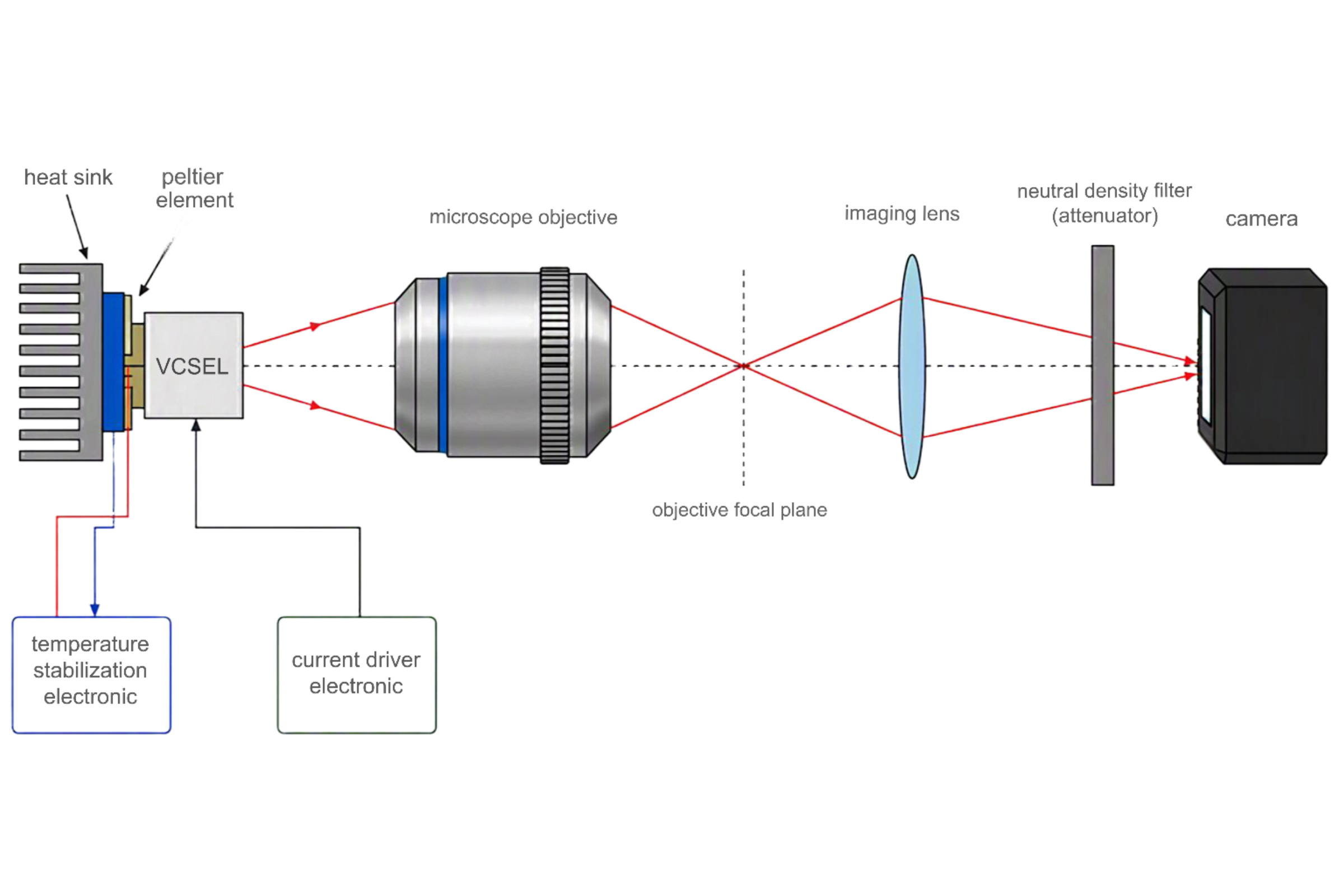}
\caption{Schematic diagram of setup for investigation of square 780 nm VCSEL. See text for detailed explanation. Drawn with help of Microsoft Copilot (Copilot Chat, Basic edition; GPT-5 chat model).
\label{fig:setup}}
\end{figure}

The experimental setup used to investigate the 780~nm VCSEL is shown in Fig.~\ref{fig:setup}. It is kept very simple on purpose in order to provide a high-fidelity measurement of the optical Fourier spectrum by using the minimum number of optical elements, which could induce distortions. The devices are mounted on a submount which is temperature controlled via a Peltier element. The devices are electrically pumped with a low-noise DC current source. The output is collimated by a high numerical aperture microscope objective (MO, Nikon CFI LU Plan EPI ELWD 100$\times$, effective focal length $f_{MO}=2$~mm, working distance 3.5~mm). In a first experiment, the distance between MO and laser is finely adjusted to image the real space intensity distribution in cavity centre onto a CCD-camera. In a second step, a second lens ($f=75$~mm) is added to image the Fourier spectrum in the back focal plan of the MO (close to the exit face) onto the same CCD-camera. The magnification is 1 within accuracy. Neutral density filters are used to attenuate the emission to prevent saturation of the camera.

The setup to study the circular VCSEL is described in \cite{schulz-ruhtenberg09a,schulz-ruhtenberg08t}. It is conceptually the same as in Fig.~\ref{fig:setup} but involved more complex analyzing optics. Crucially, the light was collected by the same high-NA MO as described above. The data presented below were taken during the experimental campaign leading to \cite{schulz-ruhtenberg09a} but where only published in the thesis of the lead author \cite{schulz-ruhtenberg08t}.

The dispersion relation from lasers of the same production batches were measured before by looking at the wavelength of modes vs.\ their transverse wavenumbers \cite{schulz-ruhtenberg05,schulz-ruhtenberg09a}. These data are replotted here using the style of dispersion curves as used in solid-state and polariton physics depicting the energy difference of transverse modes to the longitudinal resonance vs.\ transverse wavenumber. These are parabolas as expected for the discussion from Sec.~\ref{sec:theo}. I will use below the parabolic fits to convert the spatial frequency spectrum into an energy spectra without the need for an explicit measurement of the wavelength of the emitted modes. From the curvature parameter one can also obtain effective mass parameters for the photons in the cavity. These are $2.9\times 10^{-35}$kg for the square lasers and $3.1\times 10^{-35}$kg for the circular lasers. As argued for dye microcavities in \cite{klaers10} and later for semiconductor microcavities in \cite{barland21}, the low values for the effective mass indicate the potential of photon condensation at room temperature.
\begin{figure}[hbt]
\centering \includegraphics[width=75mm]{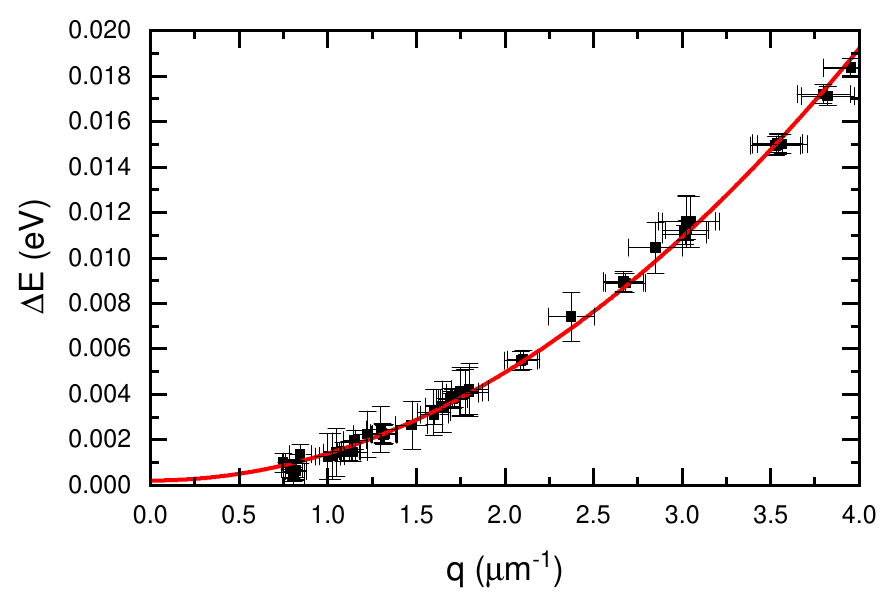} \includegraphics[width=75mm]{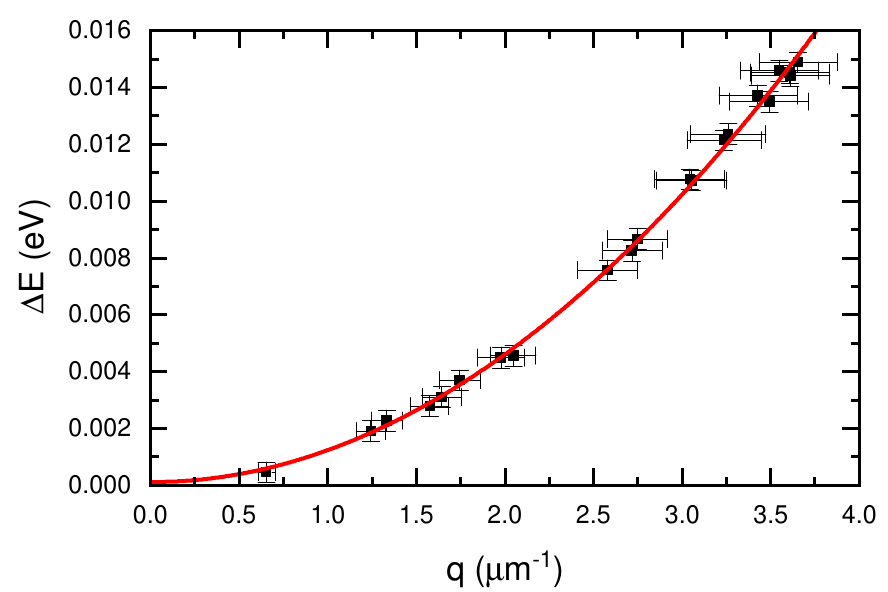}
\caption{\label{fig:dispersion}
Dispersion relation for square laser (left) and circular laser (right) with parabolic fits. Raw data for square 780 nm laser from \cite{schulz-ruhtenberg05}, for circular 980 nm laser from \cite{schulz-ruhtenberg09a}.
The solid lines results from fits to parabolas $\Delta E = A q^2 + B$ with fitting parameters $A$, $B$. }
\end{figure}

\subsection{Data analysis}\label{sec:data}
The Bose-Einstein distribution is given by
\begin{equation}\label{eq:BEC}
  \frac{n(E)}{d(E)} =\frac{1}{\exp{\frac{E-\mu}{k_B T}}-1} ,
\end{equation}
where $n(E)$ denotes the average photon occupancy at energy $E$, $d(E)$ the degeneracy, $T$ temperature, $k_B$ the Boltzmann constant and $\mu$ the chemical potential. In the experiment, the 2D Fourier spectrum $I(q_x,q_y)$ is measured on the camera.  The radial pixel distance $j$ on camera is converted to radial distances on camera $r_j$ by multiplying with pixel size $\Delta x= 3.75\, \mu$m. This distance is corrected by the magnification of the second imaging length $M$ (for the setup with the 780~nm VCSEL discussed here in detail $M=1$ within measurement accuracy). This is then converted to an angle in Fourier plane by dividing by the focal length of the microscope objective ($f_{MO}=2$) mm and then to a  transverse wavenumber by multiplying with $k=2\pi/\lambda$. In addition, one needs to account for the  image magnification:
\begin{equation} \label{eq:c}
 q= \frac{j \Delta x}{M f_{MO}} \, \frac{2\pi}{\lambda}.
\end{equation}
The $q$-values are then converted to mode energies using the dispersion relations of Fig.~\ref{fig:dispersion}.

The BEC-distribution (\ref{eq:BEC}) can then be compared to the experimentally measured distributions via a cut through the Fourier, respectively energy, spectrum. To reduce noise, it is beneficial to do some averaging over neighbouring directions. For circular lasers, one could azimuthally integrate over the full far field intensity distribution. However, for the square lasers this is not possible as they do not possess circular symmetry  and hence only a small sector is averaged over. In both cases one needs to divide by the number of pixel counts to account for the degeneracy as due to the discretization dividing by the radius is only a good approximation at large radii.

For quantitative analysis, the detected intensity on the camera has been converted to an estimated photon number in the cavity by measuring the output power directly without microscope objective and optics. The power is converted first to a photon flux and then an estimated intracavity photon number using a value of the outcoupling rate of $\kappa_m = 17.4\times 10^9$~s$^{-1}$ calculated from the device structure \cite{schulz-ruhtenberg10}. A similar approach was taken in \cite{barland21}. During these and previous investigations it has been found that changing the neutral densities filters during a current scan is not advisable as even with attempts for a careful calibration extracted photon number and photon temperature tend to have a discontinuity at the point of change of filter. Hence all investigations are done keeping the neutral density filters the same but changing the integration time of the camera. Hence the images taken for low currents (e.g.\ $I=1$~mA) have a low signal-to-noise ratio. As the analysis behaviour below threshold is not a major aim of this study, this doesn't pose an important limitation here.  Dark images are taken for every integration time and the average dark count per pixel subtracted from all images before analysis.

One can then fit the observed distribution either to the BEC-distribution (\ref{eq:BEC}) directly or to a logarithmic version where the Boltzmann tail appears then as a linear scaling region:
\begin{eqnarray}\label{eq:plot}
  \ln{(I)} & = & - \ln{\left( \exp{\left( \frac{e}{k_b T} E\mbox{[eV]}-  \frac{\mu e}{k_b T}\right)} -1\right)}\\
  & \approx & -\frac{e}{k_b T} \, E\mbox{[eV]} +  \frac{\mu e}{k_b T} \quad \mbox{for}\, E-\mu >> k_b T \label{eq:tail}
\end{eqnarray}
This allows access to temperature and chemical potential from the high energy tails ($e$ electron charge). As the identification of the appropriate region for the Boltzmann tail demands a measurement of the distribution over a large enough energy range in particular approaching condensation (i.e.\ for $\mu$ approaching zero), Ref.~\cite{pieczarka24} suggested an alternative way to fit the full BEC distribution but avoiding the nonlinear fit by looking at a suitable inversion of the distribution

\begin{equation}\label{eq:inv}
 \ln{\left( \frac{1}{\frac{n(E)}{g(E)} +1} \right)} =\frac{E-\mu}{k_B T} .
\end{equation}

\section{Laser supersolids in square VCSELs} \label{sec:square}
\begin{figure}[hbt]
\centering
\includegraphics[width=51mm]{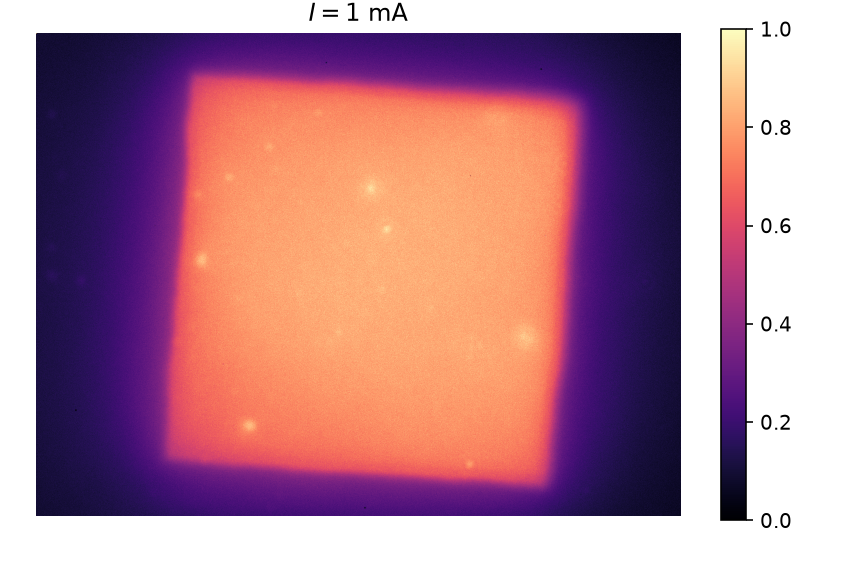}\includegraphics[width=51mm]{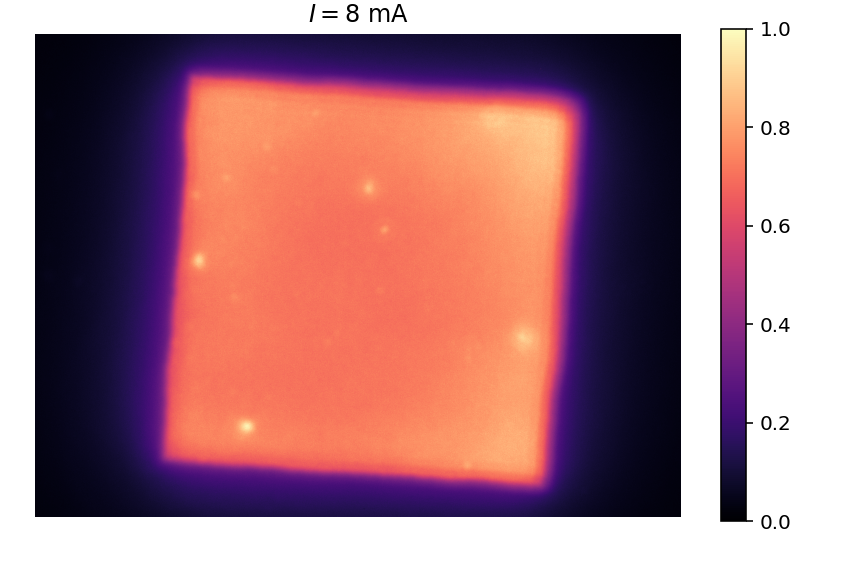}\includegraphics[width=51mm]{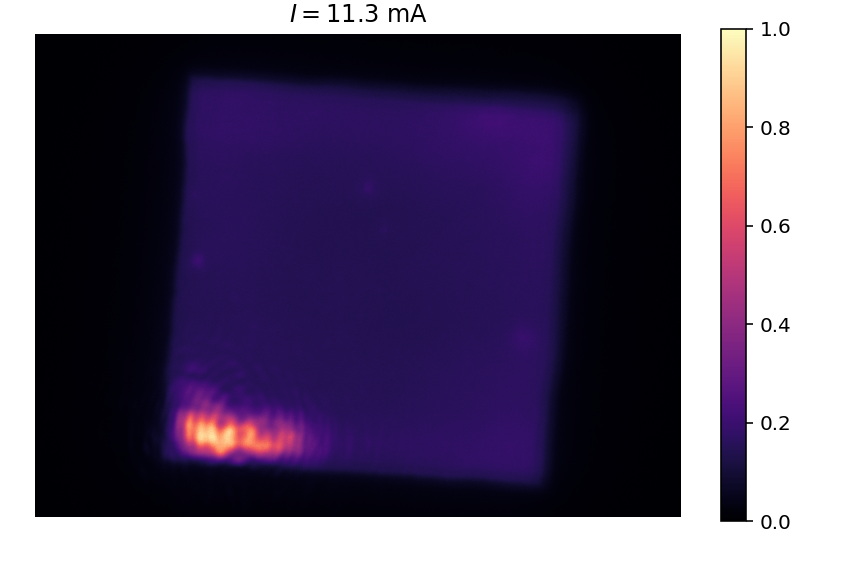}
\\
\includegraphics[width=51mm]{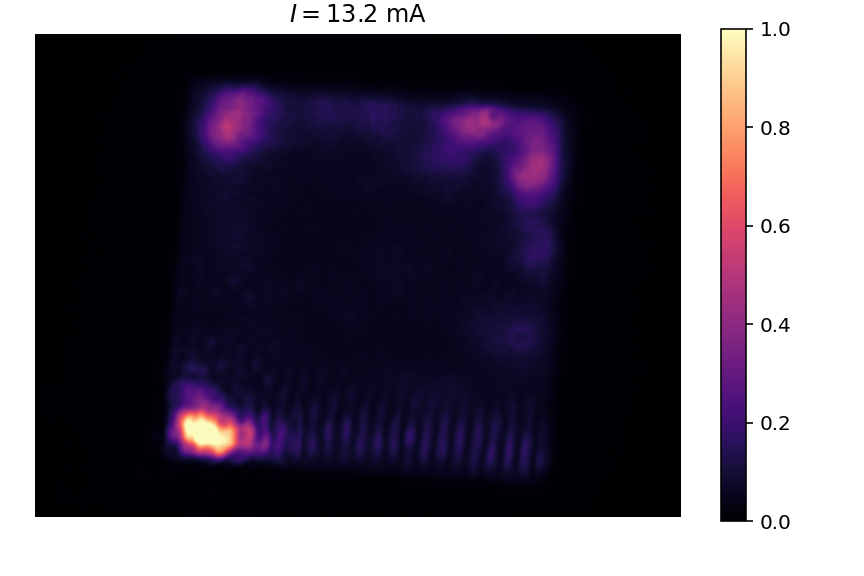}\includegraphics[width=51mm]{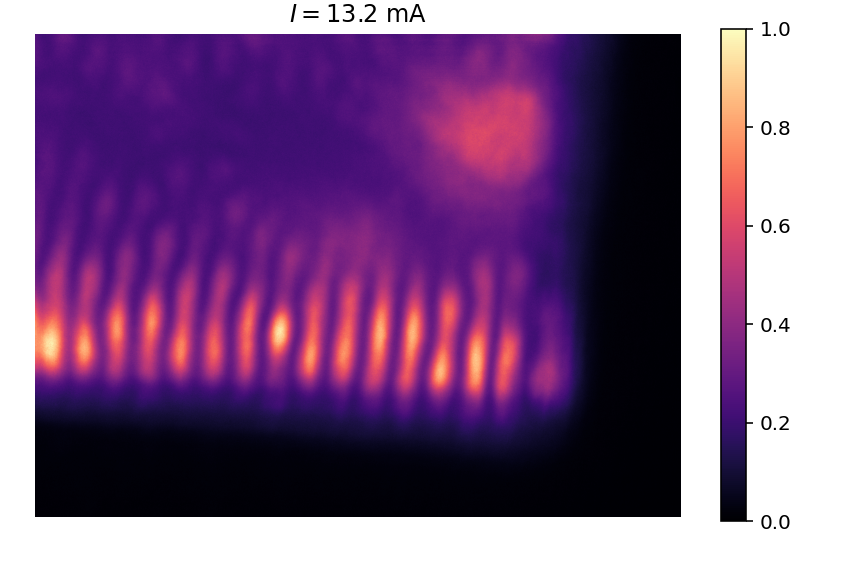}\includegraphics[width=51mm]{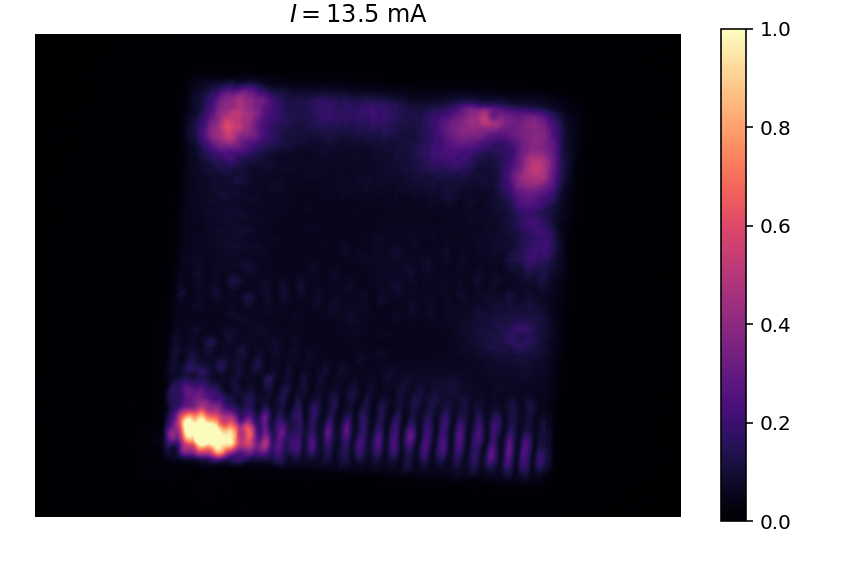}
\\
\includegraphics[width=51mm]{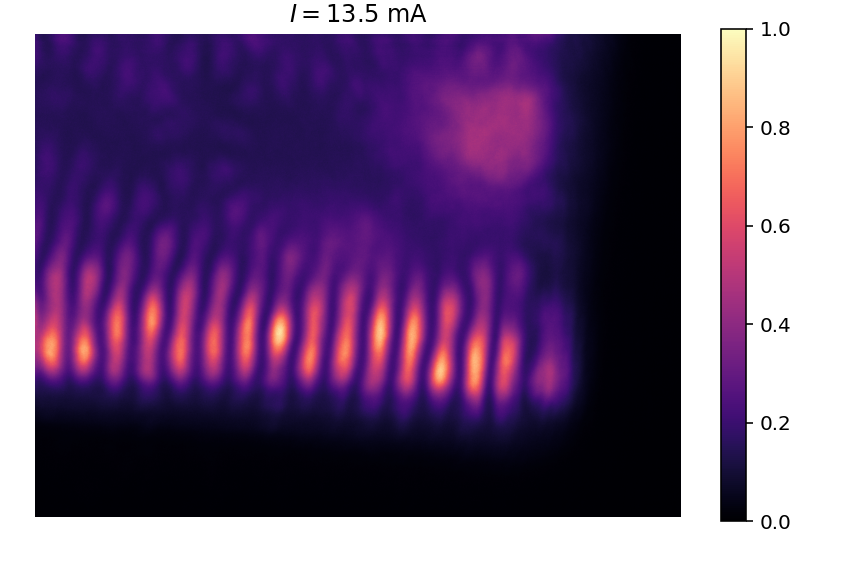}\includegraphics[width=51mm]{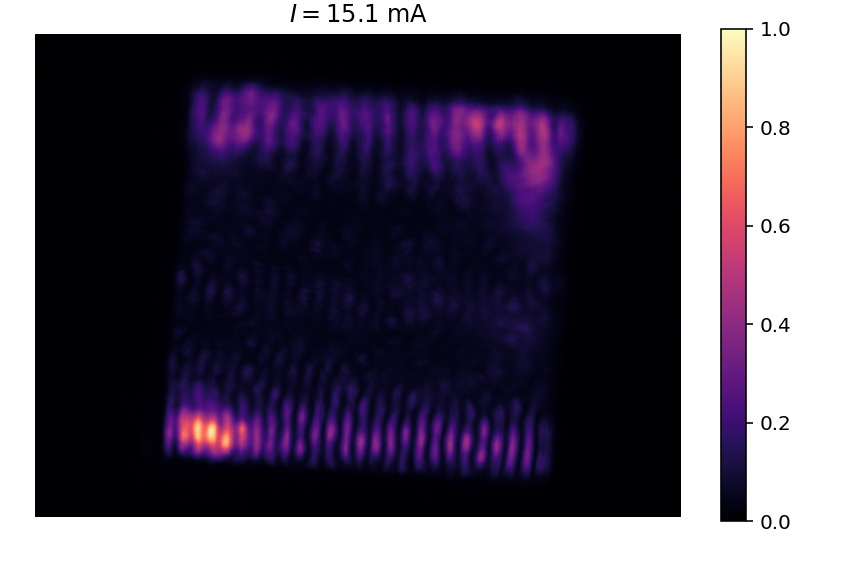}\includegraphics[width=51mm]{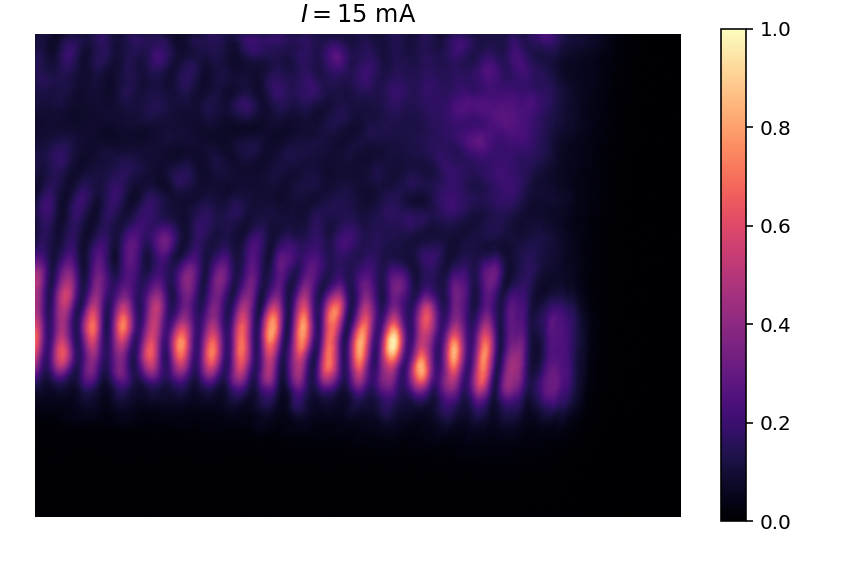}
%
\caption{\label{fig:NF_square}
Intensity distributions  in real space for square lasers with 30~$\mu$m side length for currents (given in headings) and at two different resolutions. The images showing the full laser display an area of $50\times37$~$\mu$m$^2$ and the magnified images an area of $27\times 20$~$\mu$m$^2$.  Images
are scaled to the respective maximum in order to enhance the contrast.
}
\end{figure}

\begin{figure}[hbt]
\centering
\includegraphics[width=51mm]{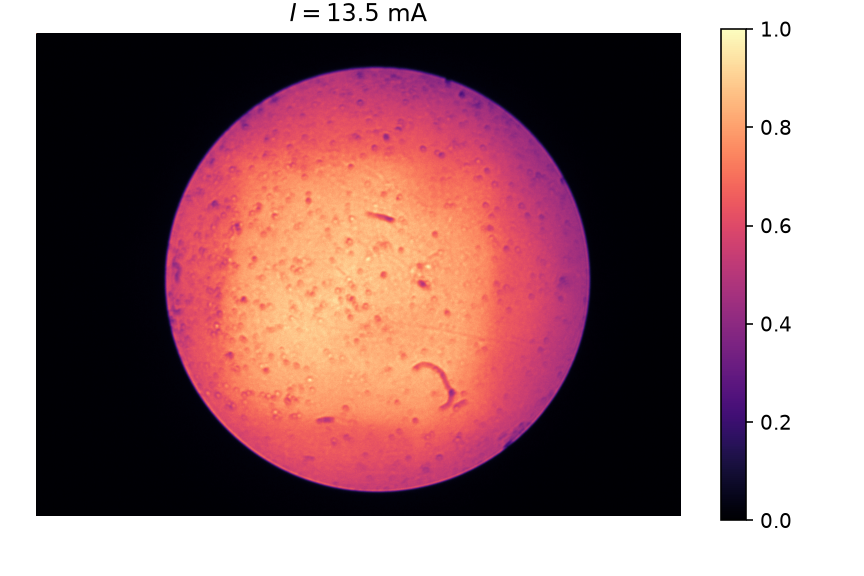}\includegraphics[width=51mm]{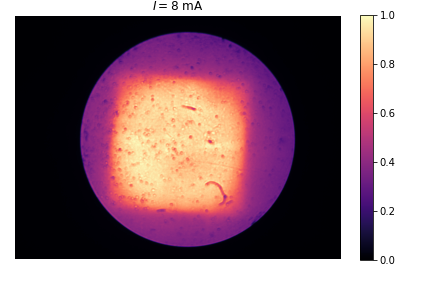}\includegraphics[width=51mm]{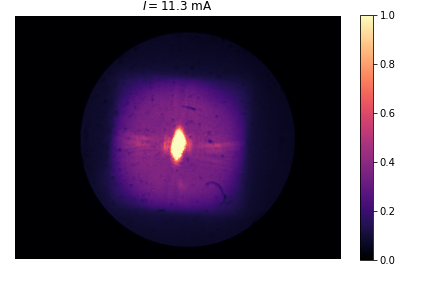}
\\
\includegraphics[width=51mm]{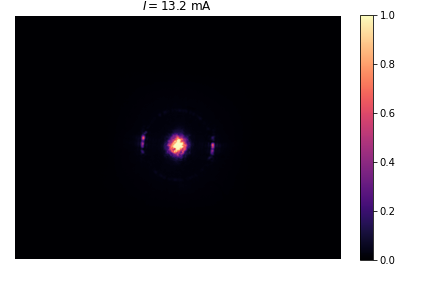}\includegraphics[width=51mm]{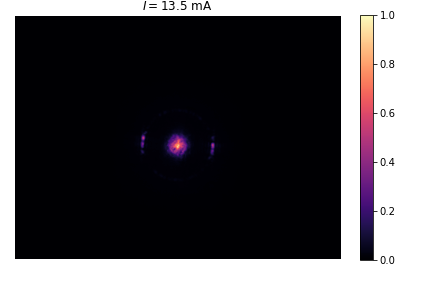}\includegraphics[width=51mm]{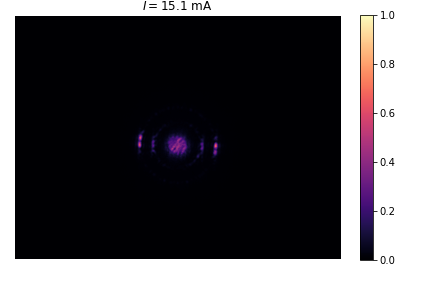}
%
\caption{\label{fig:FF_square}
Intensity distributions  in Fourier space (optical far field) for square laser with 30~$\mu$m side length for currents (given in headings) and at two different resolutions. The displayed are corresponds to images showing the full laser display an area of 9.73~$\mu$m$^{-1}$ $\times$ 7.28~$\mu$m$^{-1}$.  Images
are scaled to the respective maximum in order to enhance the contrast.
}
\end{figure}

Fig.~\ref{fig:NF_square} displays the intensity distribution in real space of the square lasers vs.\ current. At low currents ($I=1$~mA) the spontaneous emission is essentially homogeneous with a shape defined by the oxide limiting aperture. The corresponding far field images, i.e.\ Fourier spectra, are shown in Fig.~\ref{fig:FF_square}. The first obvious feature is  disk whose perimeter denotes the numerical aperture of the microscope objective at an NA of 0.8 or transverse wavenumber of 6.4~$\mu$m$^{-1}$. Within the aperture there is a square enhancement corresponding to the guided modes supported by the square oxide aperture of the VCSEL. This is clearly visible for $I=8$~mA, although faint at $I=1$~mA. In real space, the intensity distribution doesn't change much for increasing current, except for some enhancement of emission close to the perimeter and in particular at the corners. As indicated, this is typical for top-emitting VCSELs and due to the enhancement of current flow at the oxide aperture.  Increasing the current further, a first threshold is reached at $(11.0\pm 0.4)$~mA.   The displayed image is taken at $I=11.3$~mA showing intense emission in the lower left corner. In the far field, it is on axis.

\begin{figure}[hbt]
\centering \includegraphics[width=75mm]{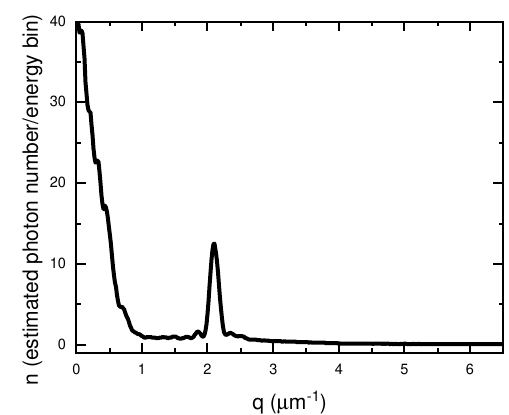} \includegraphics[width=75mm]{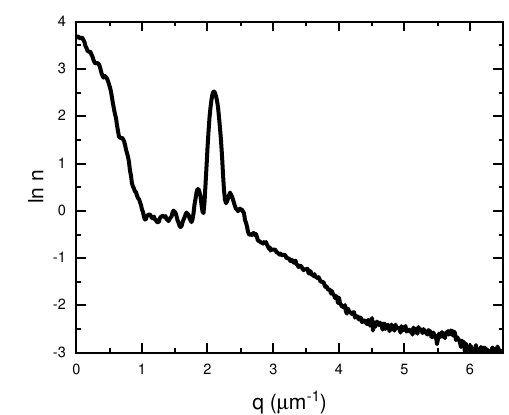}
\caption{\label{fig:q_13.5mA}
Left: Estimated photon number divided by degeneracy  (determined from emitted intensity as described in text) vs.\ transverse wavenumber for $I=13.5$~mA. Right: Same in logarithmic plot. The data are azimuthally integrated from 7$^\circ$ to -20$^\circ$ to the horizontal axis to include the full angular range of strong off-axis emission.
}
\end{figure}

Increasing the current, at 13.2~mA emission spreads over the whole lower perimeter of the VCSEL. However, it is faint compared to the dominant emission spot in the lower left corner. Hence, a magnified version of the image is supplied in which the dominant bright spot is cut off. It clearly shows a stripe-like structure. The intensity period is 1.5~$\mu$m. In Fourier space, it is characterized by off-axis peaks. They are at an angle of 0.264~rad or $q_c=2.10$~$\mu$m (see below Fig.~\ref{fig:q_13.5mA}), corresponding to a spatial of 2.989~$\mu$m, i.e.\ 3~$\mu$m. This is double the period in real space and easily understandable as the intensity structure can be considered to be a standing wave imposed by the reflections at the oxide aperture and hence alternating intensity peaks will have opposite phase. As the refractive index step at the VCSEL perimeter provides a reflection (e.g.\ \cite{chen02}), the existence of the boundaries restricts the translational symmetry present in an ideal VCSEL model to a single realization for the intensity. However, the phase of each peak still shows spontaneous symmetry breaking.  A more detailed discussion is in Sec.~\ref{sec:dis}.

Both the on-axis and the off-axis emission correspond to coherent emission. The 1:1 correspondence between emission at a defined transverse wavenumber and a defined, narrow band wavelength or frequency in the optical spectrum has been established before in the measurements of the dispersion relation (Fig.~\ref{fig:dispersion}). Further direct evidence for spatial coherence of the optical field across the stripe structure is provided by the narrowness of the off-axis peaks, which wouldn't be there, if only the intensity would be modulated but the phases of the stripes would be random (the far field intensity distribution obtained in the focal plane of the MO corresponds to the modulus squared of the Fourier transform of the optical field, not of intensity!).

Increasing the current further, the off-axis supersolid component increases in strength compared to the localized on-axis emission, see the images for $I=13.5$~mA. The off-axis peaks can be clearly distinguished without the need to overexpose the centre (as done slightly for $I=13.2$~mA). Increasing the current further, additional modes appear and  complexity is increased. For example, at $I=15.1$~mA a second stripe mode appears at the top perimeter of the device. It has a smaller spatial period than the original one. Emission becomes even more multi-moded and complex increasing the current further. Some aspects of this have been analyzed in the context of spatial laser modes in \cite{schulz-ruhtenberg05,babushkin08,schulz-ruhtenberg08t}. The appearance of structured striped states and destabilization to more complex structures with many wavenumbers is robust but details like exact existence range, the coexistence with localized on-axis emission and the shape and wavenumber of additional off-axis structures vary from VCSEL device to device. This is linked to unavoidable growth variations and growth defects over large aperture devices. I also stress that VCSEL devices can support stripe patterns covering the whole aperture, as shown in previous experiments with structures of this batch \cite{babushkin08,schulz-ruhtenberg08t}, as well as in slightly smaller 850~nm devices \cite{hegarty99}. However, I currently do not have access to working devices of better homogeneity.

\begin{figure}[hbt]
\centering \includegraphics{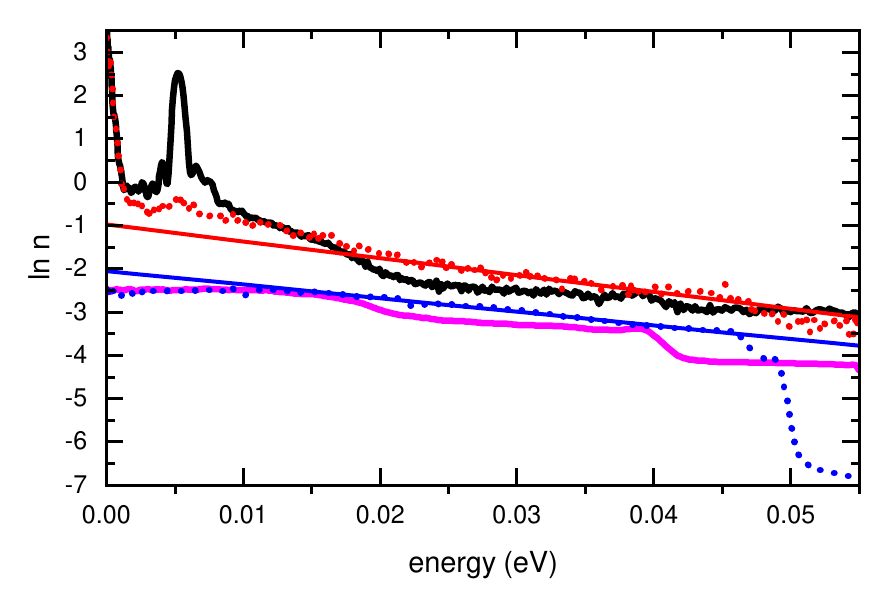}
\caption{\label{fig:energy_8mA_13.5mA}
Logarithm of estimated photon number for $I=13.5$~mA (black and magenta) and $I=8$~mA (red and blue). Thick solid lines (black and magenta) are cuts through the supersolid state (azimuthally integrated from -7$^\circ$ to 20$^\circ$). Dotted lines are cuts along the diagonal (azimuthally integrated from $126^\circ$ to $131^\circ$). The thin straight blue and red lines are linear fits to the energy range from 0.022 eV to 0.04 eV and yield a photon temperature of $369\pm 8$~K for $I=8$~mA (blue) and  $300\pm 13$~K for $I=13.5$~mA (red).
}
\end{figure}

For a more detailed analysis, Fig.~\ref{fig:q_13.5mA} plots averaged cuts through the far field distribution in linear (left) and logarithmic (right) scale. For this, the data in a sector from 7$^\circ$ to -20$^\circ$ to the horizontal axis (in a mathematically positive sense) and its mirror at 180$^\circ$ were azimuthally integrated to reduce fluctuations while capturing the whole angular range in which the off-axis peaks exist. For the cuts, the observed counts on the CCD-camera are converted to an estimated photon number as described in Sec.~\ref{sec:data}. Total photon numbers are about 2100  at 11.3~mA, 6100  at 13.2~mA, and 7300 at 13.5 mA. The peak at $q=2.10$~$\mu$m$^{-1}$ is clearly visible indicating the periodic order of the state. It exists on a pedestal of spontaneous emission which is more easily seen in the logarithmic plot. From the off-axis peak at $q_c=2.10$~$\mu$m${^{-1}}$ it drops off nearly linearly till  3.5~$\mu$m${^{-1}}$, followed by a further, sharper cut-off range around 4~$\mu$m${^{-1}}$. Then it slowly tailors off till a further small drop at 5.7~$\mu$m${^{-1}}$. 4~$\mu$m${^{-1}}$ corresponds to the maximum wavenumber with can be supported for wavevectors dominantly parallel to the device boundaries. Indeed, the investigation in \cite{schulz-ruhtenberg08t} indicated that starting from  $q \approx 3.3 - 3.5$~$\mu$m${^{-1}}$ the lasing wavevectors moved towards the diagonal. The full half length of the diagonal is  $q_{max} \approx  5.5$~$\mu$m${^{-1}}$ but the Fourier spectrum for $I=8$~mA (Fig.~\ref{fig:FF_square}) indicates that the emission starts to decay already for $q \gtrsim  4.6$~$\mu$m${^{-1}}$. Indeed maximum wavenumbers reported in \cite{babushkin08,schulz-ruhtenberg08t} for lasing modes are $q < 4.7$~$\mu$m${^{-1}}$. (For comparison, the nominal numerical aperture of the microscope objective of 0.8 corresponds to $q_{NA} = 6.4$~$\mu$m${^{-1}}$ where the display in Fig.~\ref{fig:q_13.5mA} terminates.) Thus indeed wavenumbers beyond  4~$\mu$m${^{-1}}$ are not expected to feature strongly for the angular range depicted in Fig.~\ref{fig:q_13.5mA}. However, these are accessible for cuts along the diagonal and these are included in Fig.~\ref{fig:energy_8mA_13.5mA}.

In order to investigate thermalization in high transverse modes, the wavenumber of the modes is converted to an energy (excess energy with respect to the on-axis mode) using the dispersion relation in Fig.~\ref{fig:dispersion}left. The chosen diagonal is the one from the upper left to the lower right corner (integrated over angles of $126^\circ - 131^\circ$ with respect to horizontal).

Comparing first the two curves for $I=8$~mA (blue dotted and magenta solid lines in Fig.~\ref{fig:energy_8mA_13.5mA}), i.e.\ below the transition to the structured state, they mirror each other till about 0.02~eV. This corresponds to  $q\approx 4$~$\mu$m${^{-1}}$, i.e.\ the cut-off condition parallel to the laser axes. Beyond 0.02~eV, the photon occupation centered around the structured axis (magenta solid) is lower than along the diagonal as the corresponding modes are not guided. The second drop at about 0.04~eV corresponds to $q \approx 5.8$~$\mu$m${^{-1}}$. In contrast, the photon occupation centered around the unstructured axis (blue dotted) remains high till a drop-off at 0.045-0.05~eV. 
This latter value represents the numerical aperture of the microscope objective. (That the corresponding drop is strongly apparent in the distribution along the axis might be due to the fact that the far field image is not centred within the disk defined by the numerical aperture of the microscope objective (see $I=8$~mA image in Fig.~\ref{fig:FF_square}) and demands further investigation.) The blue solid line stems from a linear fits to the energy range between 0.022~eV and 0.04~eV (taken for consistency with the detailed analysis reported below) but the approximately linear behaviour actually extends to a larger range. Interpreting this as a Boltzman tail, using Eq.~(\ref{eq:tail}), one arrives at a photon temperature of ($369\pm 8)$~K, which is a reasonable value for a mount temperature of 292~K (see discussion below).

For the photon distributions at $I=13.5$~mA (black solid and red dotted lines in Fig.~\ref{fig:energy_8mA_13.5mA}), there is again an overlap between the ones centered along the laser axis and at the diagonal for very low energies and again around  $E \approx 0.015$~eV. The peak at $E\approx 0.0052$~eV indicating the periodic order is obviously very prominent along the axis but only faint along the diagonal. The fact that it is visible at all is understandable by the fact that the oscillatory interaction in space via the diffraction of light is rotationally symmetric and hence small excitations can be driven by noise even if the main excitation is selected to be parallel to the axis by the laser boundaries (the excitation spectrum is coloured by the $q$-dependence in (\ref{eq:cSHE}) already below threshold). Beyond 0.02~eV the photon occupation drops off for the sector centred on the laser axis where it stays higher and retains a linear dependence till about 0.045~eV for the sector centered on the diagonal. A fit gives a photon temperature of $(300\pm 13)$~K. Beyond 0.045 eV there is a further decay in two steps similar to the case of   $I=8$~mA.

As the modes beyond 0.02~eV are not guided, it does not make sense to fit for a temperature (the result would be $(623\pm 40)$~K). However, it might be worthwhile to consider the approximately linear dependence between 0.01 and 0.02~eV for the black curve just above the peak. The resulting temperature is 90-130~K, clearly too low. As there is better alignment between the curves along different axis for $I=8$~mA below the threshold for structures in this region, it might be that this region is still affected by the emergence of the periodic order.

\begin{figure}[hbt]
\centering \includegraphics[width=75mm]{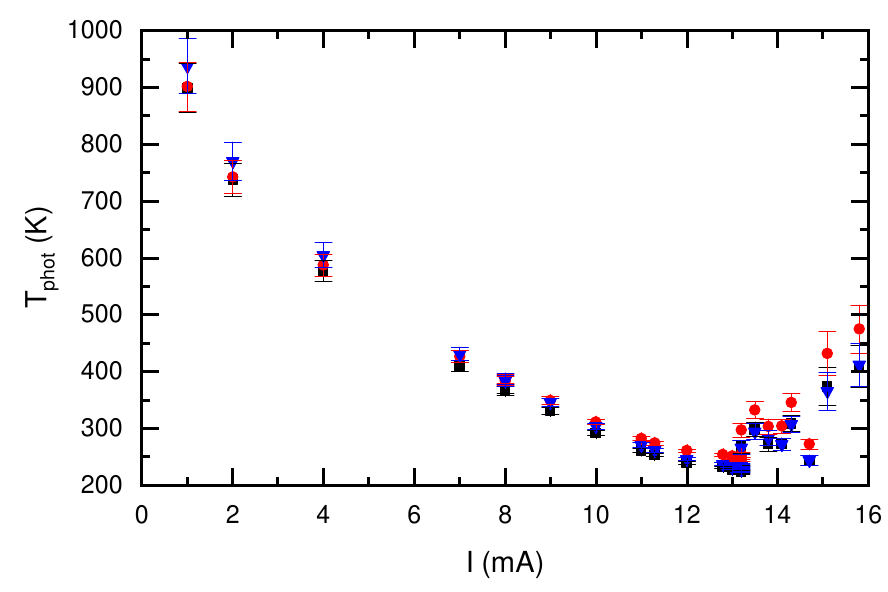} \includegraphics[width=75mm]{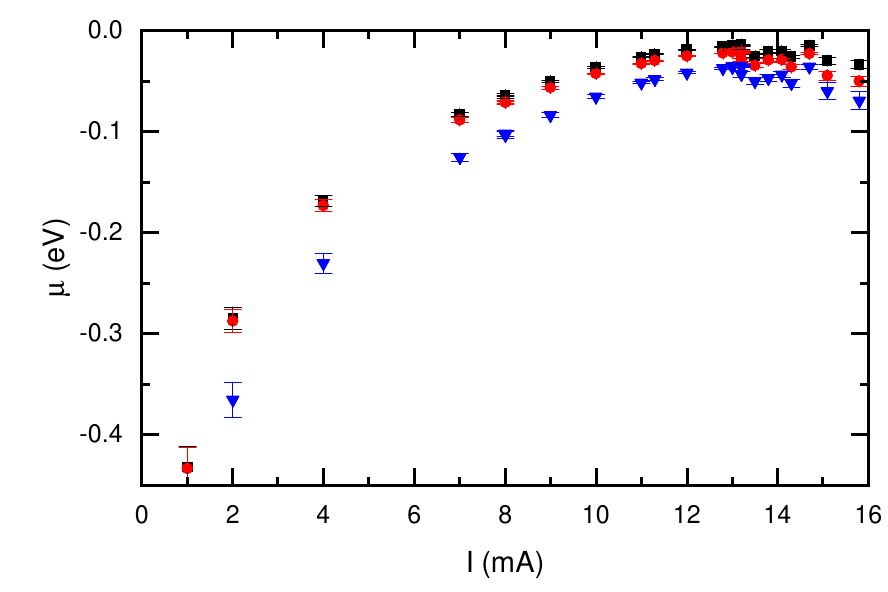}
\caption{\label{fig:T_mu}
Left: Photon temperature extracted from estimated photon numbers around diagonal (azimuthally integrated from 126$^\circ$ to 131$^\circ$) from linear fit to Boltzmann-tail (black squares), Eq.~(\ref{eq:tail}), linear fit to inverse BEC (red circles), Eq.~(\ref{eq:inv}),  and direct fit to BEC distribution (blue triangles), Eq.~(\ref{eq:BEC}). Right: same for chemical potential.
}
\end{figure}

Motivated by the observation of reasonable temperatures for the spontaneous emission background, Fig.~\ref{fig:T_mu} presents a detailed analysis of the photon temperature (left) and chemical potential (right) of the VCSEL emission vs.\ injection current. It contains data obtained from linear fits to the Boltzmann-tail (black squares), Eq.~(\ref{eq:tail}), and the inverse BEC-distribution (red circles), Eq.~(\ref{eq:inv}), and a direct nonlinear fit to the BEC distribution (blue triangles), Eq.~(\ref{eq:BEC}). The results between the different methods are fairly consistent. Photon temperature monotonously decays for increasing injection current until the transition to the structured state at 13.2~mA. The temperatures start to increase and become more scattered. Before drawing conclusions on this one needs to caution that the images taking beyond that point were taken at significantly reduced integration times to avoid saturation of the off-axis (and on-axis) peaks and hence have a reduced signal-to-noise in the high energy tails. This can be seen by comparing the blue dotted and red dotted distributions in Fig.~\ref{fig:energy_8mA_13.5mA}. Similar considerations might apply to the low current data although the data seem to follow a consistent trend there. Nevertheless, it is also clear that within the range of 8-13.2 mA photon temperatures found are within 200-400~K, i.e.\ around the temperature of the laser mount and indicate some thermalization. The question of the measured photon temperature in semiconductor microcavities is stilled a matter of debate. Ref.~\cite{barland21} gives only a single fit of 256~K for an intermediate current. Ref.~\cite{schofield24} gives values between 120~K for weak thermalization and 300~K for good thermalizaton but no dependence on excitation conditions. Ref.~\cite{pieczarka24} gives values between 125~K and 250~K for increasing current. An explanation for this is currently developed from thermodynamic considerations and indicates that the photon temperature reaches room temperature only close to the condensation threshold \cite{bojakowska26}. The data presented here are in rough agreement with this.

The chemical potential shows a monotonic increase till 13.2~mA reaching nearly zero. This is the expected behavior for a condensation phenomena. Beyond 13.2~mA data scatter and show a tendency to decrease. As for the photon temperature there is a caveat mentioned above that the signal-to-noise ratio for the high-energy tails decreases and hence the fits might not be very reliable.

\section{Laser supersolids in circular VCSELs}\label{sec:circ}
As indicated in Sec.~\ref{sec:theo}, in 2D-systems the diffractive coupling introducing the spatially oscillatory interaction responsible for periodic states is not only translationally invariant but also isotropic allowing for spontaneously breaking of the translational and rotational symmetry. However, the planar-planar cavities used in VCSELs are only marginally stable as there is no confinement and off-axis waves will leave the resonator once reaching the boundaries. This is counteracted in VCSELs by the oxide aperture providing effective waveguiding and turning these leaky states into guided modes. As discussed above, for the square VCSEL the square aperture restricts the rotational symmetry and imposes boundary conditions on the spatial phase limiting the freedom to choose phase in real, finite devices although that choice is available in the thermodynamic limit (infinite device without boundaries). Circular devices retain the rotational symmetry but still have boundaries. However, it turns out that the `nuisance' of current enhancement close to the perimeter, which led to the concentration of localized and striped structures at the VCSEL perimeter in Fig.~\ref{fig:NF_square} can be turned into an advantage in circular devices as close enough to threshold the lasing modes (or photon condensate, respectively supersolids) can be limited to a ring around the perimeter. This correspond than to a quasi-1D system with periodic boundary conditions allowing for spontaneous symmetry breaking.

\begin{figure}[hbt]
\centering\includegraphics[clip, trim=1cm 21.5cm 5.5cm 2cm,width=0.9\textwidth,clip=]{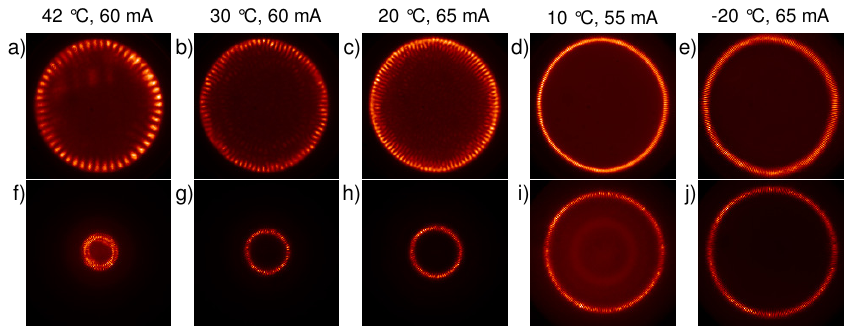}
\caption{\label{fig:length-exp-80-1_temp}
Real space Laser structures in real space (a-e) and far-field images (f-j)) of circular VCSEL at different temperatures, just above
threshold. The respective pump rates are 0.25, 0.19, 0.27, 0.27, 0.29 with respect to threshold.
The range of the far-field images is $-2.8$ to $2.8\,\mu$m$^{-1}$.
The color table indicated on the right (black to red to
white) is used for all intensity images throughout this thesis. Images
are scaled to the respective maximum in order to enhance the contrast.
}
\end{figure}

Corresponding experiments for a circular VCSEL emitting at 980~nm are reported in Fig.~\ref{fig:length-exp-80-1_temp}. The upper row shows real space intensity distributions, the lower row the Fourier spectra. The current values are chosen to be 20-30\% above threshold such that the structures are well developed but secondary modes didn't appear, yet, or are at least very weak.  All show a periodic structure with a well defined transverse wavevector along the perimeter of the laser as evidenced also by the narrowness of the ring in Fourier space.  Decreasing the temperature decrease the lattice spacing and increases the transverse wavenumber. In the framework of laser theory, this is understood by the interplay of the cavity and gain shifts with temperature. For the devices under study, the rates for the shift of the cavity resonance were determined
to be 0.06 ± 0.01 nm/K (heat sink temperature) and 0.008±0.001 nm/mA (Ohmic heating) \cite{schulz-ruhtenberg09a}. The shift of the gain maximum with temperature is about 0.32 nm/K (for InGaAs emitting around 980 nm, \cite{rodriguez05}). Due to the differential shift the gain is optimal for different high order modes within the dispersion curve in Fig.~\ref{fig:dispersion}right. A more detailed discussion in the context of photon thermalization and laser supersolids is provided in the next section, Sec.~\ref{sec:dis}.

\begin{figure}[hbt]
\centering\includegraphics[clip, trim=1cm 21.5cm 5.5cm 2cm,width=0.9\textwidth]{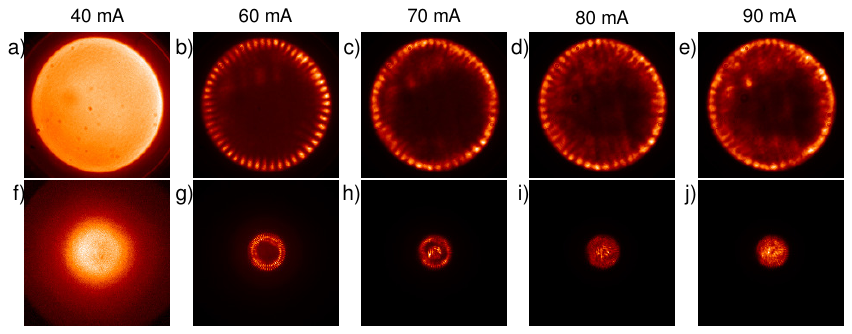}
\caption{\label{fig:length-exp-80-1_curr_42}
Dependence of real space (a-e) and far-field (f-j) emission of circular laser on current at 42$^{\circ}$C heat sink temperature. The
respective pump rates are $-0.17$, 0.25, 0.45, 0.66, 0.87 with respect to threshold. See caption of Fig.~\ref{fig:length-exp-80-1_temp} for further details.
}
\end{figure}

Fig.~\ref{fig:length-exp-80-1_curr_42} reports the development of the structures vs.\ injection current for a particular mount temperature. Below threshold (-17\%) the real space intensity distribution (Fig.~\ref{fig:length-exp-80-1_curr_42}a) is essentially homogenous but shows a small enhancement at the perimeter. The Fourier spectrum (Fig.~\ref{fig:length-exp-80-1_curr_42}f) is broad but excitation is close enough to threshold such it shows already some enhancement around the wavenumber of the periodic structure to emerge. This is similar to the longitudinal modes of an edge-emitting lasers being discernable in the spectrum already below, but close enough to threshold \cite{hakki75} and their study can be used to learn something about the gain spectrum and other laser parameters   \cite{hakki75,rodriguez05}. At 25\% above threshold a periodic structure along the laser perimeter is well developed (Fig.~\ref{fig:length-exp-80-1_curr_42}b) and emission is clearly off-axis (Fig.~\ref{fig:length-exp-80-1_curr_42}g). This constitutes an essentially pure periodic laser modes or light supersolid. Increasing the injection current, emission spreads to the centre of the device (Fig.~\ref{fig:length-exp-80-1_curr_42}c-e)and is predominantly at lower wavenumbers (Fig.~\ref{fig:length-exp-80-1_curr_42}h-i). The slight reduction in overall wavenumber are due to the self-heating of the device due to the Ohmic heating causing a change of detuning condition.  The behavior matches qualitatively the behavior in the square laser around and beyond $I=15.1$~mA but not reported there in detail. However, the initial periodic state is cleaner in the circular VCSEL than in the square VCSEL as there is no competing on-axis emission caused by localized lasing and the pumping is apparently more homogeneous along the perimeter allowing for a mode spanning the whole device perimeter.

\section{Interpretation}\label{sec:dis}
The stripe-like transverse VCSEL modes described above share many properties with supersolids. Eq.~(\ref{eq:SCSHE}) is translationally and phase invariant. As for any incoherently pumped laser, photon condensate or polariton condensate, the U(1)-phase symmetry is spontaneously broken by the field emerging above threshold. The emergent field is temporally and spatially coherent. The latter is explicitly demonstrated by the narrowness of the Fourier peaks matching the corresponding results of time-of-flight-spectra for atomic supersolids. VCSEL modes break also spontaneously the translational symmetry in the thermodynamic limit, i.e.\ the infinite system, or with periodic boundary conditions.

However, finite size effects influence the observability of spontaneous symmetry breaking but within the constraints of the experimental scheme, the remaining symmetries are explored. For the square VCSEL, boundary condition imply that the position of intensity peaks is fixed. Assuming that the oxide aperture provides infinite potential depth (e.g.\ done in \cite{chen02}) this can be easily demonstrated as then the only allowed wavefunctions, e.g.\ at boundary $x=0$, would be $E_+= \sin{(qx)}$ and $E_- = -\sin{(qx)}=\sin{(qx+\pi)}$. These are shifted by half a period indicating that a discrete spatial symmetry might be broken. There is some resemblance to so-called lattice supersolids in cavity QED which break a $\mathbb{Z}_2$-symmetry. In these transversely pumped single-mode cavities, either odd or even locations on a checkerboard lattice can be populated and are linked to discrete phases of the intra-cavity field  \cite{baumann10,mottl12}. It was argued that a discrete spatial symmetry has been broken \cite{mottl12} and the resulting spatially structured state represents a lattice supersolid \cite{leonard17}. However, the analogy is superficial as in the case discussed here the two realizations of the field interact in the same way with the cavity reservoir as it responds to intensity whereas in the lattice supersolid the odd/even sites are distinctively different. The two realizations are linked by a spatial symmetry but the correct underlying symmetry is the U(1) phase symmetry and any realization with $E_+= \sin{(qx)}\,\exp{(-i\omega t+\phi)}$ with arbitrary $\phi$ will have an equivalent spatially shifted counterpart in $E_-= \sin{(qx)}\,\exp{(-i\omega t+\phi +\pi)}$.

The circular laser allow for spontaneous symmetry breaking along the quasi-1D ring along the perimeter due to the periodic boundary conditions. Obviously, an important question is whether disorder present in any real device will lead to pinning. Corresponding investigations are outstanding. Ref.~\cite{muszynski26} reported recently a supersolid polariton state in a room-temperature microcavity with organic active layers. They find pinning close to threshold giving way to spontaneous symmetry breaking further above threshold. However, the supersolid is very small, only about 1-3 periods. The supersolid state observed in cryogenic GaAs-based polariton waveguides \cite{trypogeorgos25} extends about many periods but involves detection over many realisations. Indication for spontaneous symmetry breaking is inferred from the fact that the modulation of the real space structures is only about 2.6\%, much smaller than expected for the single realization. These two examples indicate that spontaneous symmetry breaking is possible in solid-state samples matching the complexity and growth challenges of a VCSEL.

\begin{figure}[hbt]
\centering\includegraphics[width=\textwidth]{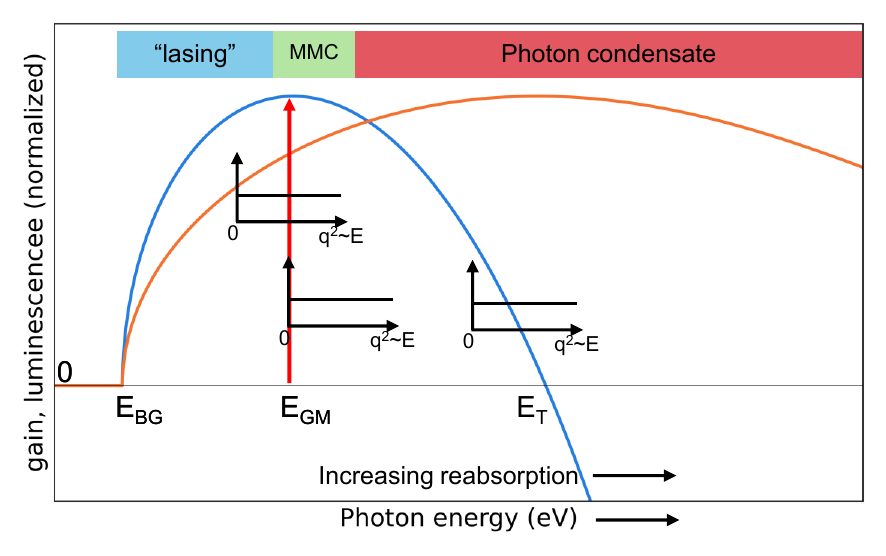}
\caption{Schematic shape of gain and luminescence vs.\ energy (both normalized to maximum) for a typical semiconductor. $E_{EB}$ is the energy of the bandgap energy, $E_{GM}$ the energy of maximum gain, $E_T$ the energy where the pumped system reaches transparency again. The thin black horizontal line indicates zero gain, i.e.\ transparency. In the upper part of the figure, experimental observations for photon condensates in non-monolithic semiconductor microcavities \cite{schofield24} are indicated {\em tentatively} and {\em qualitatively} as the exact energy scale mapping is not known. MMC denotes multi-mode condensation.
\label{fig:gain}}
\end{figure}

Eq.~(\ref{eq:SCSHE}) can be thought of a $T=0$-mean-field description of a laser light supersolid similar to the GPE providing the mean-field description of the pure condensate as an essentially classical wave equation for BECs. The further interesting aspect discussed above is that the supersolid state will be  coupled  to the spontaneous background and hence intriguing thermodynamic questions like photon thermalization and condensation arise. For a qualitative discussion Fig.~\ref{fig:gain} shows a toy sketch of a semiconductor gain spectrum under moderate pumping (i.e.\ surpassing the transparency threshold in some energy interval). There is net gain in a small range close to the band gap, whereas for higher energies there is net absorption (blue line). In the laser context, from the theory discussed in conjunction with (\ref{eq:MBE}), (\ref{eq:SCSHE}) off-axis emission in a  structured state will occur if the cavity resonance is below the energy of the gain peak $E_{GM}$ as then a high-order mode is overlapping with the gain maximum and will have highest net gain. Moving the cavity resonance towards the gain peak (achieved here by increasing the temperature) the transverse wavenumber decreases until the cavity resonance is aligned with the gain peak. Then the fundamental mode ($q=0$ in infinite device) will take over and will continue to be the highest net gain mode if the cavity resonance shifts further. However, the threshold will increase.

The luminescence spectrum $S(E,N)$ (orange line) can be obtained -- assuming thermalization -- from the gain spectrum $g(E)$  as \cite{schofield24}:
\begin{equation}
S(E,N) \approx \frac{g(E)}{e^{\frac{E-\mu(N)}{k_B T}} -1} ,
\end{equation}
where the chemical potential $\mu$ depends on carrier, respectively photon, number  $N$. It is the difference between the Fermi energies of the conduction and valence band. It marks the transparency point $E_T$ in Fig.~\ref{fig:gain}. For high energies of the cavity resonance, all transverse modes are in an energy range where there is strong reabsorption of the emitted luminescence and due to the high Finesse of the cavity photons can experience many absorption-reemission cycles before leaving the cavity.  Hence thermalization is good and condensation occurs into the fundamental mode. This is the mechanism for photon condensation proposed and demonstrated first in \cite{klaers10} for dye-filled microcavities and later for semiconductor microcavities \cite{barland21,pieczarka24,schofield24}. In the upper part of the figure, I indicated {\em tentatively} and {\em qualitatively} (as the exact mapping is not known) the experimental observations for photon condensates in non-monolithic semiconductor microcavities \cite{schofield24}. Moving to lower energies than the ones with good thermalization and condensation in the ground state, they observe a state of `multi-mode condensation' (originally introduced for dye-filled cavities in \cite{hesten18}) in which emission in the ground state (the condensate) coexist with emission at higher wavenumber and energy. For even smaller photon energies, there is no emission in the ground state any more but only in high-energy states. This is termed `lasing' in \cite{hesten18,schofield24}.  The justification for this attribution is that reabsorption and hence quality of thermalization decrease going to lower energy and hence one moves from a quasi-equilibrium condensate  to a strongly out-of-equilibrium situation, i.e.\ lasing. This was first demonstrated in \cite{schmitt15}. For semiconductor microcavities the gradual loss of quality of thermalization is documented in Fig.~S7 of \cite{schofield24}.  Although I find the distinction between `lasing' and `multi-mode condensate' based solely on the presence or absence of emission from the ground state a bit arbitrary, the tendency described is certainly correctly. Theoretically, the continuous cross-over from condensation to lasing was treated in \cite{kirton13,kirton15} for dye-filled microcavities. The situation in semiconductors has been addressed in \cite{loirette-pelous23,kraus26,figueiredo26a}.  From the point of laser theory, multi-mode states like the  MMC are expected if the cavity mode is just around the gain peak as then the gain for fundamental and higher-order modes are nearly degenerate. Corresponding emission states can be observed in VCSELs \cite{schulz-ruhtenberg08t}.

Hence the expectations from laser, respectively photon condensation, theory for the emission properties vs.\ photon energy match quite well qualitatively. For high energy emission, thermalization is strong and `lasing' can be interpreted as a condensation phenomenon, slightly modified by the losses of the cavity. For lower photon energies, emission shifts to structured states with competition and coexistence between them in an intermediate transition region. As the break-down of thermalization is gradual, it is not a-priori clear that the transition or cross-over between `lasing' and `condensation' is the same point as the transition as between ground state emission and higher-order mode emission. In atomic systems, there can be a direct transition between the thermal state into the supersolid \cite{sohmen21}. The data presented here are not conclusive but there are indications for thermal backgrounds in the structured, supersolid emission states which seem to deserve further investigations.

\section{Conclusion and outlook}\label{sec:sum}

The light structures discussed are the weak coupling analogue of the light structures emerging from the strongly coupled microcavity discussed in strong coupled microcavities \cite{trypogeorgos25,muszynski26}. They show coherence and, within the limitations compatible with device technology, spontaneous symmetry breaking. They exist on -- and emerge spontaneously from -- a background of spontaneous photons, which are at least partially thermalized. Hence it appears to be fruitful to investigate them in the framework of the rapidly evolving field of supersolids. One difference to atomic supersolids is that atomic transport in the latter can be considered to be purely transverse, at least in principle, whereas the photonic coupling is not provided by light coupling within the 2D-quantum wells but by light travelling to the mirrors of the microcavity and back.  The diffractive dephasing described by the $ia\nabla^2 E$ term in Eqs.~(\ref{eq:E}) during this propagation is the decisive nonlocal spatial coupling leading to supersolid formation. This is in spite of the apparent 2D-nature of Eqs.~(\ref{eq:MBE}), (\ref{eq:SCSHE}).


Suggestions for further work are manifold. Obviously, it would be useful to investigate more devices. One aspect are systematic measurements on the thermal background of circular devices as an isotropic Fourier spectrum will simplify analysis and interpretation.  One should also clarify the possibility of spontaneous symmetry breaking along the perimeter of the lasers. The other aspect is looking at stripe patterns covering the whole aperture of a square laser. As indicated, this is feasible to achieve even for fairly large 30-40~$\mu$m-sized device \cite{babushkin08,schulz-ruhtenberg08t} but I currently do not have access to homogeneous enough working devices.  As for a given numerical aperture of the collecting MO lower carrier wavelengths give access to higher wavenumbers and hence higher energy in the tails, this would be ideally in 780 nm or even red VCSELs.

It is interesting to note that the polariton systems showing spontaneous either clear or at least indications of spontaneous symmetry breaking \cite{trypogeorgos25,muszynski26} are optically pumped and indeed one might expect that the smooth envelope of a Gaussian or super-Gaussian pump has a less restrictive effect on the spatial phase of the structure than electrical pumping with hard boundaries. Nevertheless, at least for the thermodynamic investigations one still needs a waveguide to maintain the exchange of photons within guided modes. However, for sure the optical pumping would provide more flexibility for optimizing devices to different or combinations of figures of merit.

Coming back to the question of interactions, larger aperture versions of the circular devices have been used to investigate spatial laser solitons \cite{tanguy08,radwell09}. This provides direct evidence for attractive interactions of the order of 50~GHz or  $2\times 10^{-4}$eV. Fingerprints of this might be accessible in careful measurements of the development of the chemical potential either locally or in nice, homogeneous devices. Interactions are attractive for emission around the gain peak (Henry's $\alpha$-factor is positive for bulk and quantum well semiconductors) and hence the supersolid structures will have attractive interactions. Nevertheless, there is typically no collapse as for the GPE or NLSE in 2D. First, high intensities will lead to saturation of the carrier density and hence the need to invoke higher, stabilizing orders of the field \cite{bjorkholm74} than the cubic one in GPE, NLSE and the SHE (\ref{eq:SCSHE}). Second, the dissipation by the cavity helps to prevent collapse \cite{firth96a,ackemann09}. However, repulsive interaction due to a negative $\alpha$-factor should be accessible at high energies (e.g.\ \cite{ogasawara84}), i.e.\ for homogenous photon condensates, not supersolids. This regime is interesting, although not widely explored, as it is not very attractive to run an efficient laser. Another way to influence interactions is the use of quantum dots. Due to their ideally symmetric atom-like spectrum one would expect $\alpha=0$ in the gain peak, $\alpha<0$ for higher energies and $\alpha>0$ for lower energies. In practise, complications like Coulomb interactions, coupling to higher quantum dot states etc.\ change this simple picture \cite{schneider02,chow20} but zero \cite{xu04} or even negative \cite{smowton02} $\alpha$-factors have been reported under gain conditions at least in some operating regimes. Hence, there is some scope for investigations of light supersolids also with zero or small or repulsive interactions.

\paragraph{Acknowledgements} I am grateful for useful discussions with Peter Kirton on photon condensation, Konstantinos  Lagoudakis on semiconductor microcavities,  Gian-Luca Oppo on transverse laser structures and Robin Kaiser, Guillaume Labeyrie,  Gian-Luca Oppo, Kelsey O'Donnel and Gordon Robb on supersolids of light in general. Kelsey O'Donnel and Claude Sonnet 5.5 (Anthrophic 2026, https://claude.ai) helped with some aspects of coding. Figs. \ref{fig:basic-vcselscheme}a and b, \ref{fig:length-exp-80-1_temp}  and \ref{fig:length-exp-80-1_curr_42} are from a previous collaboration with Malte-Schulz-Ruhtenberg and part of his dissertation \cite{schulz-ruhtenberg08t}. I am grateful for his approval to use them to illustrate these investigations. The work was partially supported by the Engineering \& Physical Sciences Research Council (EPSRC) via grant number UKRI 2897.


\end{document}